\documentclass[aip,amsmath,amssymb,reprint]{revtex4-1}

\usepackage{amsmath,amssymb,mathtools} 
\usepackage{bm}
\usepackage{braket}
\usepackage{cancel}
\usepackage{mathptmx}

\usepackage[english]{babel}
\usepackage[T2A]{fontenc}
\usepackage[utf8]{inputenc}
\usepackage[dvipsnames]{xcolor} 
\usepackage{graphicx}
\usepackage{dcolumn}
\usepackage{multirow}
\usepackage[normalem]{ulem}
\usepackage{verbatim}
\usepackage[caption=false]{subfig} 

\usepackage{hyperref}
\hypersetup{colorlinks=true,linkcolor=blue,citecolor=blue,urlcolor=blue}

\def\be{\begin{equation}}
\def\ee{\end{equation}}
\def\bea#1\eea{\begin{align}#1\end{align}}
\def\BEA{\begin{eqnarray}}
\def\EEA{\end{eqnarray}}
\def\BC{\begin{cases}}
\def\EC{\end{cases}}

\usepackage{booktabs}
\usepackage{url}
\newcommand{\cmi}{cm$^{-1}$}
\newcommand{\Tr}{\mathfrak{T}}

\graphicspath{{figures/}}
\begin{document}
\title{%
Resonant terahertz absorption in a lateral
AlGaAs/GaAs plasmonic crystal at temperatures up to 200 K
}
\author{P. A. Bushuykin}
\affiliation{Institute for Physics of Microstructures, Russian Academy of Sciences,
7 Akademicheskaya St., Afonino, Nizhny Novgorod 603087, Russia}

\author{M. A. Fadeev}
\affiliation{Institute for Physics of Microstructures, Russian Academy of Sciences,
7 Akademicheskaya St., Afonino, Nizhny Novgorod 603087, Russia}

\author{A. A. Yantser}
\affiliation{Institute for Physics of Microstructures, Russian Academy of Sciences,
7 Akademicheskaya St., Afonino, Nizhny Novgorod 603087, Russia}

\author{V. V. Belkov}
\affiliation{Ioffe Institute, Russian Academy of Sciences,
26 Politekhnicheskaya St., St. Petersburg 194021, Russia}

\author{V. Yu. Kachorovskii}
\affiliation{Ioffe Institute, Russian Academy of Sciences,
26 Politekhnicheskaya St., St. Petersburg 194021, Russia}

\author{V. M. Muravev}
\affiliation{Institute of Solid State Physics, Russian Academy of Sciences,
2 Academician Ossipyan St., Chernogolovka 142432, Russia}

\author{G. S. Sokolovskii}
\affiliation{Ioffe Institute, Russian Academy of Sciences,
26 Politekhnicheskaya St., St. Petersburg 194021, Russia}

\author{A. S. Astrakhantseva}
\affiliation{Institute of Solid State Physics, Russian Academy of Sciences,
2 Academician Ossipyan St., Chernogolovka 142432, Russia}

\author{I. V. Gorbenko}
\affiliation{Ioffe Institute, Russian Academy of Sciences,
26 Politekhnicheskaya St., St. Petersburg 194021, Russia}

\author{P. A. Gusikhin}
\affiliation{Institute of Solid State Physics, Russian Academy of Sciences,
2 Academician Ossipyan St., Chernogolovka 142432, Russia}

\author{S. M. Makarovskaya}
\affiliation{Institute of Solid State Physics, Russian Academy of Sciences,
2 Academician Ossipyan St., Chernogolovka 142432, Russia}

\author{S. O. Potashin}
\affiliation{Ioffe Institute, Russian Academy of Sciences,
26 Politekhnicheskaya St., St. Petersburg 194021, Russia}

\author{A. A. Grachev}
\affiliation{Institute for Physics of Microstructures, Russian Academy of Sciences,
7 Akademicheskaya St., Afonino, Nizhny Novgorod 603087, Russia}

\author{O. M. Litovchenko}
\affiliation{Institute for Physics of Microstructures, Russian Academy of Sciences,
7 Akademicheskaya St., Afonino, Nizhny Novgorod 603087, Russia}

\author{S. V. Morozov}
\affiliation{Institute for Physics of Microstructures, Russian Academy of Sciences,
7 Akademicheskaya St., Afonino, Nizhny Novgorod 603087, Russia}

\date{\today}

\begin{abstract}
Lateral plasmonic crystals (LPCs) based on two-dimensional electron systems offer a promising platform for tunable terahertz  optoelectronics, provided their resonances persist up to practical operating temperatures. 
Here, we study the THz transmission spectra of a grating-gated AlGaAs/GaAs LPC from 10 to 200~K, tracking the second- and third-order plasmon modes from the impurity-dominated to the electron--phonon-scattering regime. Crucially, these higher-order modes persist up to 200~K—well above liquid-nitrogen temperature—demonstrating the viability of AlGaAs/GaAs LPCs for cryogenically cooled THz emitters and detectors. Furthermore, the observed resonance frequencies are in excellent agreement with  a simple Kronig–Penney model, while their temperature dependence follows the thermal variation of the effective mass obtained from independent cyclotron resonance measurements.

\end{abstract}
\maketitle

Plasma oscillations in low-dimensional systems have attracted sustained research efforts over the past decades, bridging fundamental physics with promising technological applications~\cite{Maier2007}. Several key features make two-dimensional (2D) plasmons particularly attractive for implementation  of tunable devices such as terahertz (THz) emitters \cite{Dyakonov1993} and detectors \cite{Dyakonov1996}. First, their  velocity is approximately an order of magnitude higher than the electron drift velocity, paving the way for ultrafast transistor operation. Second, plasmonic resonators with characteristic dimensions of a few micrometers—fabricated from standard semiconductor heterostructures (such as Si/SiGe, AlGaAs/GaAs, and AlGaN/GaN) or graphene — naturally operate in the  THz frequency range. In addition, the velocity of gated 2D plasmons—such as those in field-effect transistors—can be readily tuned over a wide range via the gate voltage. 

A major impetus to 2D plasmonics was provided by the realization of lateral plasmonic crystals (LPCs), which comprise a two-dimensional electron system (2DES) topped with a thin dielectric layer and a periodic single- or double-grating metallic gate. Because the grating period dictates the resonant plasmon wavelength, micrometer-scale gratings naturally support plasma oscillations in the terahertz (THz) range, making these structures highly relevant for THz electronics. Prospective applications of LPCs include tunable THz emitters~\cite{Mikhailov1998, Kachorovskii2012, Moiseenko2020, Boubanga-Tombet2020} and detectors~\cite{Allen2002, Knap2009, Muravev2012, Lusakowski2014, Gayduchenko2021}, phase shifters~\cite{Muravev2022, Muravev2023}, and THz radiation rectifiers utilizing the ``ratchet'' effect~\cite{Ivchenko2011, Popov2011, Olbrich2011, Rozhansky2015, Olbrich2016, Faltermeier2017, Faltermeier2018, Hubmann2020, Sai2021, Monch2022, Monch2023, Gorbenko2026}.  

From a fundamental standpoint, one of the most remarkable properties of LPCs is that the plasma wave velocity is spatially modulated and can be electrically tuned over a wide range via an applied gate voltage. This spatial modulation opens band gaps in the plasmonic spectrum, yielding a gate-tunable plasmonic band structure. 

Most importantly for practical device implementation, owing to their significantly larger active area, LPCs achieve much stronger radiative coupling than isolated field-effect transistor resonators. This enhanced coupling enables the observation of high-quality-factor plasmon resonances at elevated temperatures~\cite{Muravjov2010, Boubanga-Tombet2020, Khisameeva2025}: up to 170~K in AlGaN/GaN heterostructures~\cite{Muravjov2010} and up to 300~K in graphene-based devices~\cite{Boubanga-Tombet2020}.

The search for optimal LPC material platforms capable of efficient operation at elevated temperatures remains an active area of research. In this context, AlGaAs/GaAs heterostructures appear particularly most promising. Compared with AlGaN/GaN-based nitride systems – where sharp plasmon resonances have been observed up to 170~K~\cite{Muravjov2010} – AlGaAs/GaAs heterostructures exhibit substantially longer electron momentum relaxation times, \(\tau _{e}\). For instance, a value of \(\tau_e \sim 0.85\)~ps at \(T = 10\)~K was reported for AlGaN/GaN~\cite{Sai2023},) whereas \(\tau_e > 3\)~ps at \(T = 5\)~K has been achieved in AlGaAs/GaAs~\cite{Khisameeva2025}. Furthermore, the epitaxial growth technology for AlGaAs/GaAs heterostructures is considerably more mature than that for graphene-based devices, even though room-temperature plasmon resonances have already been demonstrated in the latter~\cite{Boubanga-Tombet2020}.
Nevertheless, previous experimental studies of plasmon resonances in AlGaAs/GaAs-based LPCs have been restricted to cryogenic temperatures (\(T \le 10\)~K; see Ref.~[\onlinecite{Khisameeva2025}] and references therein), leaving the area of high-temperature plasmons including  thermal evolution of the plasmonic spectrum largely unexplored.

The purpose of this work is to address this gap by investigating an AlGaAs/GaAs-based
LPC both at low temperatures, where impurity scattering dominates, and at elevated
temperatures, where increasingly strong electron--phonon scattering broadens and
suppresses the resonances. We experimentally study the evolution of THz transmission
spectra over a broad temperature range from 10 to 200~K. The results make it
possible to distinguish the contributions of different broadening mechanisms and
to assess the temperature range over which such structures can be used in practice.

\begin{figure}
  \includegraphics{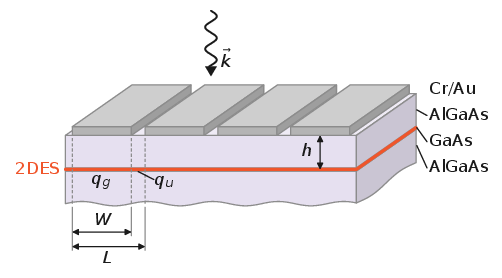}
  \caption{Schematic of the AlGaAs/GaAs heterostructure with a metallic grating.
  $L$ is the grating period, $W$ is the strip width, $h$ is the distance from the
  grating to the 2DES, $q_g$ and $q_u$ are the plasmon wave vectors beneath the
  metallic strips and in the regions between them, respectively, and $\vec k$ is
  the wave vector of the incident radiation. Layer thicknesses are not to scale.}
  \label{fig:structure}
\end{figure}

We investigated plasmon resonances in the transmission spectrum of an AlGaAs/GaAs
heterostructure with a metallic grating at temperatures ranging from 10 to 200~K.
The same sample was previously studied at 5~K in Ref.~[\onlinecite{Khisameeva2025}].
The AlGaAs/GaAs heterostructure (Fig.~\ref{fig:structure}) was grown by molecular
beam epitaxy and contains a 20-nm-thick GaAs quantum well (QW) with
Al$_{0.24}$Ga$_{0.76}$As barriers. The upper barrier is 210~nm thick. The
density of two-dimensional electrons in the QW is $n_{2D} = 1.47\times10^{12}$~cm$^{-2}$,
and the electron mobility at liquid-helium temperature is
$\mu = 101\,000$~cm$^2$/(V$\cdot$s). A Cr(24~nm)/Au(200~nm) metallic grating
with a period $L = 8$~$\mu$m and a strip width $W = 6.5$~$\mu$m was deposited
on the heterostructure by thermal evaporation.

The LPC transmission spectra were measured using a Bruker Vertex~80v Fourier-transform
infrared spectrometer with a mercury lamp as the radiation source and a liquid-helium-cooled
silicon bolometer with polymethylpentene (TPX) entrance windows as the detector.
A thin polyethylene terephthalate (Mylar) film served as the beam splitter. The sample
was placed in an Advanced Research Systems DE-202 closed-cycle cryostat with a temperature
range of 8--300~K and TPX windows. The mercury-lamp radiation, modulated by the
interferometer, was incident normal to the sample surface. Although the source radiation
was unpolarized, the metallic grating acted as a polarizer. Fabry--P\'erot oscillations
arising from the sample substrate were removed by Fourier processing with a resolution
of 2~\cmi{} (0.06~THz).

\begin{figure}
  \includegraphics{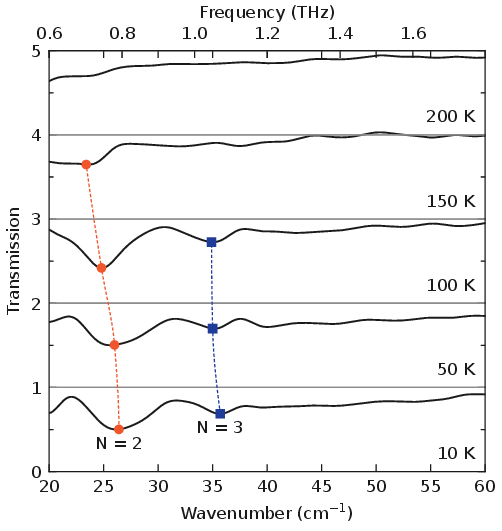}
  \caption{Transmission spectra of the AlGaAs/GaAs structure with a metallic
  grating at temperatures from 10 to 200~K. The transmission spectrum of the same
  structure without the grating was used as the reference. The spectral resolution
  is 2~\cmi{} (0.06~THz). For clarity, successive spectra are vertically offset
  by 1. Circles and squares indicate resonances of the second ($N = 2$) and third
  ($N = 3$) harmonics, respectively; dashed lines connect resonances belonging to
  the same harmonic.}
  \label{fig:spectra}
\end{figure}

The transmission spectra measured at 10, 50, 100, 150, and 200~K are shown
in Fig.~\ref{fig:spectra}. Resonances corresponding to the second and third
harmonics of the two-dimensional plasmon can be identified. As seen in
Fig.~\ref{fig:spectra}, the second-harmonic resonance is no longer resolved at
200~K, while the third-harmonic resonance disappears by 150~K. The fundamental
resonance near 0.4~THz (13.3~\cmi) could not be observed because it falls
outside the operating range of the beam splitter (20--120~\cmi).

Each transmission resonance was fitted with a Lorentzian-like
function~\cite{Sai2023,Mikhailov1998}:
\begin{equation}
  \Tr(\nu) = \frac{\Tr_{\max}\,(\nu^2 - \nu_r^2)^2 + \Tr_{\min}\,\nu^2\Delta^2}{(\nu^2 - \nu_r^2)^2 + \nu^2\Delta^2},
  \label{eq:lorentz}
\end{equation}
where $\Tr_{\max}$ and $\Tr_{\min}$ are the maximum and minimum transmission
coefficients, respectively, $\nu_r$ is the plasmon resonance frequency, and
$\Delta$ is the full width at half maximum (FWHM) of the transmission resonance.
The fitting results are summarized in Table~\ref{tab:fit}. 

\begin{table}
  \caption{Parameters obtained by fitting the transmission resonances with
  Eq.~\eqref{eq:lorentz}.}
  \label{tab:fit}
  \begin{ruledtabular}
  \begin{tabular}{ccccc}
    Mode & $T$, K & $\nu_r$, THz (\cmi) & $\Delta$, THz (\cmi) & $Q = \nu_r/\Delta$ \\
    \hline
    \multirow{4}{*}{2} & 10  & 0.79 (26.4) & 0.23 (7.6) & 3.5 \\
                       & 50  & 0.78 (26.0) & 0.24 (8.0) & 3.3 \\
                       & 100 & 0.74 (24.8) & 0.15 (4.9) & 5.1 \\
                       & 150 & 0.70 (23.4) & 0.19 (6.2) & 3.8 \\
    \hline
    \multirow{3}{*}{3} & 10  & 1.07 (35.7) & 0.14 (4.6) & 7.7 \\
                       & 50  & 1.05 (35.0) & 0.1 (3.4)  & 10.3 \\
                       & 100 & 1.05 (34.9) & 0.12 (3.9) & 8.9 \\
  \end{tabular}
  \end{ruledtabular}
\end{table}

The resonance frequencies observed in the measured transmission spectra
(Table~\ref{tab:fit}) are well described by the one-dimensional plasmonic crystal
model developed in Refs.~[\onlinecite{Popov2011, Kachorovskii2012, Petrov2017, Gorbenko2024, Gorbenko2025, Khisameeva2025, Gorbenko2026b}].
Let us  briefly describe this model. The metallic grating periodically modulates two-dimensional electrons, forming alternating gated (screened) and ungated (unscreened) regions.
 In both regions, the long-wavelength plasmon dispersion, $\omega_{\rm p}(q)$, is given by \cite{Stern1967, Chaplik1972}
\be
\omega_{\rm p}(q) = \sqrt{\frac{4\pi e^2 n_{2D}\, q}{m^* \varepsilon(q)}},
\ee 
where  function $\epsilon(q) $ is different in two regions. 
In gated region\cite{Chaplik1972}
\be
\varepsilon_{\rm g}(q) = \varepsilon_{\rm buf} + \frac{\varepsilon_{\rm bar}}{\tanh(qh)},
\label{Eq_eps_g}
\ee 
while in ungated region\cite{Volkov1988}
\be
\varepsilon_{\rm u}(q) = \varepsilon_{\rm buf} + \varepsilon_{\rm bar}\,\frac{1 + \varepsilon_{\rm bar}\tanh(qh)}{\varepsilon_{\rm bar} + \tanh(qh)}.
\label{Eq_eps_u}
\ee 
In above equations, $n_{2D}$ is the density of two-dimensional electrons in the QW,  $m^*$ is the electron
effective mass in the QW, taken to be $0.0716m_0$ for GaAs at $T = 10$~K,
where $m_0$ is the free-electron mass~\cite{Dzhikirba2023}. The distance between
the 2DEG and the metallic grating was taken as $h = 220$~nm. The quantities $\varepsilon_{\rm buf}$ and
$\varepsilon_{\rm bar}$ are the dielectric permittivities of the lower and upper
AlGaAs barriers, respectively. For an Al fraction of 24\%, both are equal to
12.22~\cite{Ioffe}.

For fixed frequency, $\omega,$  the wave vectors in gated and ungated regions, $q_{\rm g} = q_{\rm g}(\omega)$ and,  $q_{\rm u} = q_{\rm u}(\omega)$, respectively, are given by  solutions of  transcendent equations  
\be
\omega = \omega_{\rm p} (q_{\rm g,u}), 
\label{Eq_q_gu}
\ee

In the   long-wavelength limit,  $q h \ll 1,$ Eqs.~\eqref{Eq_q_gu}  simplify to the well known formulas:
\be
q_{\rm g} = \omega/s, \, \, \, s = \sqrt{\frac{4 \pi e^2 n_{2D} h}{m^* \varepsilon_{\rm bar}}}
\ee
and
\be
q_{\rm u} = \frac{m (1+\varepsilon_{\rm bar})}{4 \pi n_{2D} e^2} \omega^2.
\ee
In this work, instead of using the long-wavelength limit, we 
numerically solve Eq.\eqref{Eq_q_gu} together with  Eqs.\eqref{Eq_eps_g},\eqref{Eq_eps_u} 
to achieve higher accuracy.

The dispersion of the LPC can be derived within the Kronig–Penney framework  by using continuity of the electric potential and current at the interfaces between adjacent regions \cite{Kachorovskii2012, Petrov2017}. The validity of this approach has been demonstrated by its quantitative and qualitative agreement with several independent experiments \cite{Sai2023, Dub2024, Khisameeva2025}.
The   Kronig–Penney  dispersion relation, $\omega(q)$,  is implicitly given by 
 $$B(\omega) D(\omega) =  \sin^2{\left(\frac{q L}{2}\right)},$$ where $q$ as the plasmon quasimomentum and zeroes of the factors
\be
B(\omega) = \cos{\frac{q_{\rm g} L_{\rm g}}{2}} \sin{\frac{q_{\rm u} L_{\rm u}}{2}} + \eta \sin{\frac{q_{\rm g} L_{\rm g}}{2}} \cos{\frac{q_{\rm u} L_{\rm u}}{2}}
\label{Eq_B_w}
\ee
and 
\be
D(\omega) = \cos{\frac{q_{\rm g} L_{\rm g}}{2}} \sin{\frac{q_{\rm u} L_{\rm u}}{2}} + \frac{1}{\eta} \sin{\frac{q_{\rm g} L_{\rm g}}{2}} \cos{\frac{q_{\rm u} L_{\rm u}}{2}}
\ee
define  the so called bright and dark modes respectively\cite{Gorbenko2024, Khisameeva2025, Gorbenko2026b}.
Here, $L_{\rm u} = L-W$, $L_{\rm g} = W,$
($L$ and $W$ are the grating period and strip width), 
and $\eta = q_{\rm u}/q_{\rm g}$.   In our structure, $L = 8$~$\mu$m and $W = 6.5$~$\mu$m. Importantly, the 
 structure has inversion center,  so that only bright modes can be excited by an external electromagnetic field with  normal incidence. Then, $q = 0$, and   positions of plasmonic resonances obey  \be B(\omega) = 0,
 \label{eq:B}
 \ee 
 while dark modes remain optically inactive.   Numerical solution of Eq.~\eqref{eq:B}   yields a discrete set of two-dimensional plasmon resonance frequencies, which are  listed in Table~\ref{tab:model}.

\begin{table}
  \caption{Theoretical plasmon resonance frequencies for an LPC with
  $L = 8$~$\mu$m and $W = 6.5$~$\mu$m calculated using the model in
  Eqs.~\eqref{Eq_eps_g}-\eqref{Eq_q_gu}, \eqref{Eq_B_w}.}
  
  \label{tab:model}
  \begin{ruledtabular}
  \begin{tabular}{cc}
    Mode number & $\nu_r$, THz (\cmi) \\
    \hline
    1 & 0.4 (13.4) \\
    2 & 0.76 (25.4) \\
    3 & 1.07 (35.8) \\
  \end{tabular}
  \end{ruledtabular}
\end{table}

\begin{figure}
  \includegraphics{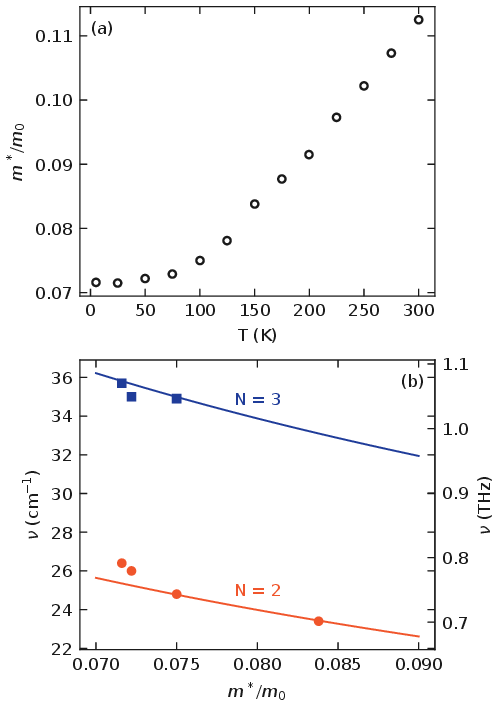}
  \caption{(a)~Temperature dependence of the effective mass $m^*$ obtained
  from cyclotron resonance measurements on the same AlGaAs/GaAs structure
  in Ref.~[\onlinecite{Dzhikirba2023}]. (b)~Resonance frequencies of the second
  ($N = 2$, circles) and third ($N = 3$, squares) plasmon harmonics as functions
  of the effective mass. Symbols show the experimental resonance frequencies
  using the $m^*$ values from Ref.~[\onlinecite{Dzhikirba2023}]; solid curves show
  the results of the model in Eqs.~\eqref{Eq_eps_g}-\eqref{Eq_q_gu}, \eqref{Eq_B_w}.}
  \label{fig:mass}
\end{figure}

  As seen from  Table~\ref{tab:fit}, the plasmon resonance frequencies depend 
 on temperature with a  temperature-induced   shift about 0.1~THz.
A comparable
temperature-induced shift was observed in AlGaN/GaN-based LPCs in
Ref.~[\onlinecite{Dub2026}], where the second-harmonic frequency of the two-dimensional
plasmon decreased by 0.1~THz as the temperature increased from 10 to 150~K.
Within the Kronig-Penney model, the resonance frequency depends, among
other parameters, on the electron effective mass. The temperature dependence
of the observed frequencies can therefore be explained by taking into account
the temperature dependence of the effective mass. Effective masses at 10, 50,
100, and 150~K [Fig.~\ref{fig:mass}(a)] were taken from the cyclotron resonance
measurements performed on the same AlGaAs/GaAs heterostructure in Ref.~[\onlinecite{Dzhikirba2023}]. These values were used to establish the experimental
dependence of the plasmon resonance frequencies on $m^*$. In the calculations,
the effective mass at $T = 5$~K was assumed to be equal to that at $T = 10$~K,
since Fig.~\ref{fig:mass}(a) shows that $m^*$ varies only slightly at low
temperatures. The resulting dependence, together with theoretical estimates
 is shown in Fig.~\ref{fig:mass}(b). 
  Looking at this picture, we conclude that 
  using Kroneg-Penni model with the effective mass taken from Ref.~[\onlinecite{Dzhikirba2023}] yields    excellent agreement with experiment.

It should be noted that a similar effect of such a substantial temperature
dependence of the effective mass  has been
observed in AlGaN/GaN structures~\cite{Hofmann2012,Pashnev2020,Armakavicius2024,Dub2026}.
Possible explanations include conduction-band nonparabolicity, interaction with
optical phonons, strain effects, and other mechanisms. However, estimates of
these contributions do not account for the full experimentally observed
variation in the effective mass~\cite{Armakavicius2024}. Furthermore, effective
masses obtained using measurements in the THz and mid-infrared (IR) spectral
ranges can differ substantially. In Ref.~[\onlinecite{Armakavicius2024}], measurements
of the THz optical Hall effect indicated an almost twofold increase in the
effective mass, whereas analogous mid-IR measurements showed an approximately
constant value. Thus, the apparent temperature dependence of the effective
mass may actually reflect a frequency-dependent dynamical effect 
(polaron effect) that cannot
be adequately described by a conventional Drude model with a constant effective
mass. Nevertheless, this effect significantly influences the observation of
plasmon and cyclotron resonances, as well as the THz optical Hall effect.

The linewidths of the observed transmission resonances also change only
slightly below 100~K. This indicates a high-quality factor (see also the
$Q$ values in Table~\ref{tab:fit}) and the stability of plasma oscillations
in AlGaAs/GaAs over this temperature range.

The depth of a transmission resonance is determined by the nonradiative
decay rate $\gamma_e$ of the plasmon mode, equal to the inverse electron
momentum relaxation time $\tau_e$, and by the mode-dependent radiative
decay rate $\Gamma_e$~\cite{Mikhailov1998}. The minimum transmission
coefficient at a plasmon resonance is given by Eqs.~(40) and (41) of Ref.~[\onlinecite{Mikhailov1998}]:
\begin{equation}
  \Tr_{\min}(\nu_r) = \left(\frac{\gamma_e}{\gamma_e + \Gamma_e}\right)^2 .
  \label{eq:tmin}
\end{equation}

As temperature increases, $\gamma_e$ increases, primarily because of
enhanced electron scattering by optical phonons.
The optical phonon energy is 35~meV, corresponding to a temperature of
approximately 410~K; thus, optical phonons can make a significant
contribution to scattering at temperatures of several hundred kelvin.
In contrast, the radiative decay rate $\Gamma_e$ is nearly temperature
independent and is inversely proportional to the plasmon mode
number~\cite{Mikhailov1998}. With increasing temperature, $\gamma_e$
becomes much larger than $\Gamma_e$, absorption and reflection by the
sample become negligible, and the transmission coefficient approaches
unity.

Using the models of Ref.~[\onlinecite{Lee1983}] for electron scattering in a
two-dimensional gas by acoustic deformation-potential (DA), polar acoustic
(PA), and polar optical (PO) phonons, including screening, we can estimate
the corresponding contributions to the electron mobility in the GaAs layer.
At 5~K, these mobilities are $\mu_{DA} = 2.65\times10^6$~cm$^2$/(V$\cdot$s),
$\mu_{PA} = 8.99\times10^6$~cm$^2$/(V$\cdot$s), and $\mu_{PO} \to \infty$,
respectively. The effective mobility associated with the combined scattering
by remote ionized impurities, background impurities in the QW, and interface
roughness can also be determined from the measured total mobility
$\mu = 101\,000$~cm$^2$/(V$\cdot$s), giving
$\mu_{other} = 1.06\times10^5$~cm$^2$/(V$\cdot$s). Because these
nonphonon scattering mechanisms are nearly temperature independent~\cite{Lee1983},
the temperature dependence of the electron mobility $\mu$ in the QW can be
calculated from
\begin{subequations}
\label{eq:mobility}
\begin{gather}
  \mu = \frac{e}{m^*}\,\tau_e,
  \label{eq:mu}\\
  \gamma_e = \frac{1}{\tau_e} = \frac{1}{\tau_{DA}} + \frac{1}{\tau_{PA}} + \frac{1}{\tau_{PO}} + \frac{1}{\tau_{other}}.
  \label{eq:matthiessen}
\end{gather}
\end{subequations}

\begin{figure}
  \includegraphics{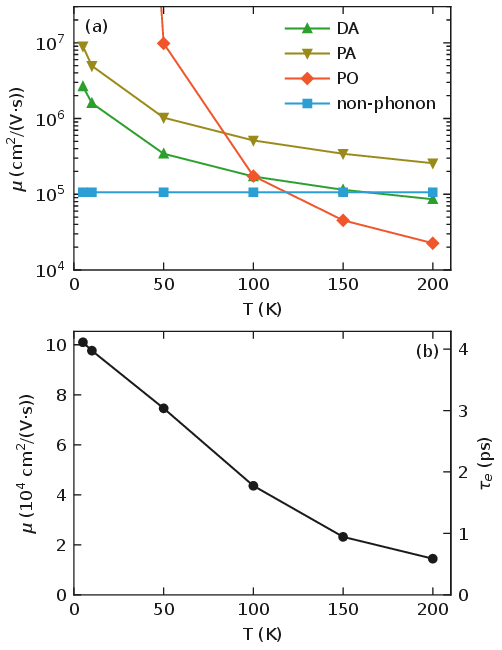}
  \caption{(a)~Calculated temperature dependence of the contributions
  of different scattering mechanisms to the electron mobility in the
  AlGaAs/GaAs heterostructure: acoustic deformation-potential (DA),
  polar acoustic (PA), and polar optical (PO) phonon scattering, as well
  as scattering by remote ionized impurities, background impurities
  in the quantum well, and interface roughness (non-phonon).
  (b)~Total electron mobility; the right-hand axis shows the electron
  momentum relaxation time $\tau_e$ obtained from the mobility using
  Eq.~\eqref{eq:mu} with a constant effective mass.}
  \label{fig:mobility}
\end{figure}

The calculated temperature dependences of $\mu$ and $\tau_e$, together
with the contributions of the individual scattering mechanisms, are shown
in Fig.~\ref{fig:mobility}. These estimates agree well with the momentum
relaxation times measured for the same heterostructure by cyclotron
resonance in Ref.~[\onlinecite{Dzhikirba2023}]. Thus, according to
Eq.~\eqref{eq:tmin}, the temperature dependence of the electron momentum
relaxation time explains the observed suppression of the two-dimensional
plasmon resonance amplitudes at elevated temperatures. Higher-order
harmonics disappear at lower temperatures because their radiative decay
rates $\Gamma_e$ are smaller.

To conclude, we measure the THz transmission spectra of a grating-gated  AlGaAs/GaAs LPC across a temperature range of 10 to 200 K, monitoring the evolution of second- and third-order plasmon resonances from the impurity-scattering to the electron–phonon-scattering regime. Notably, these higher-order modes remain observable up to 200 K—far above liquid-nitrogen temperature—which confirms the practical potential of AlGaAs/GaAs LPCs for cryogenically cooled THz sources and sensors. Additionally, the experimental resonance frequencies  are accurately captured by a basic Kronig–Penney model, and their temperature shifts are consistent with the thermal dependence of the effective electron mass derived from independent cyclotron resonance data.

\begin{acknowledgments}
This work was supported by the Russian Science Foundation (Project No.~24-62-00010).
\end{acknowledgments}

\bibliography{main}

@PREAMBLE{
 "\providecommand{\noopsort}[1]{}" 
 # "\providecommand{\singleletter}[1]{#1}%" 
}

@article{Knap2009,
  title = {Field Effect Transistors for Terahertz Detection: Physics and First Imaging Applications},
  volume = {30},
  url = {https://link.springer.com/article/10.1007/s10762-009-9564-9},
  DOI = {10.1007/s10762-009-9564-9},
  number = {11},
  journal = {J Infrared Milli Terahz Waves},
  author = {Knap, W.  and Dyakonov, M.  and Coquillat, D.  and  Teppe, F. and Dyakonova, N. and  Łusakowski, J. and Karpierz,  K. and Sakowicz, M. and Valusis, G. and Seliuta, D. and Kasalynas, I. and El Fatimy, A. and Meziani, Y. M.  and  Otsuji, T.},
  year = {2009},
  month = aug,
  pages = {1319–1337}
}

@article{Volkov1988,
  author  = {Volkov, V. A. and Mikhailov, S. A.},
  title   = {Edge magnetoplasmons: low frequency weakly damped excitations in inhomogeneous two-dimensional electron systems},
  journal = {Soviet Physics JETP},
  year    = {1988},
  volume  = {67},
  number  = {8},
  pages   = {1639--1653},
  note    = {[Zh. Eksp. Teor. Fiz. \textbf{94}, 217--241 (1988)]},
  url     = {https://jetp.ras.ru/cgi-bin/dn/e_067_08_1639.pdf}
}

@article{Gorbenko2026,
  title = {\textcolor{black}{Ratchet effect in lateral plasmonic crystal: Giant enhancement due to interference of “bright” and “dark” modes}},
  author = {Gorbenko, I. V. and Potashin, S. O. and Kachorovskii,  V. Yu.},
  journal = {arXiv},
  volume = {2601.12073},
  year = {2026\color{black}},
  url = {https://doi.org/10.48550/arXiv.2601.12073}
}

@article{Muravev2012,
  title={Plasmonic detector/spectrometer of subterahertz radiation based on two-dimensional electron system with embedded defect},
  author={Muravev, VM and Kukushkin, IV},
  journal={Applied physics letters},
  volume={100},
  pages = {082102},
  number={8},
  year={2012},
  publisher={AIP Publishing},
  url = {https://doi.org/10.1063/1.3688049}
}

@article{Gayduchenko2021,
  title={Tunnel field-effect transistors for sensitive terahertz detection},
  author={Gayduchenko, Igor and Xu, SG and Alymov, Georgy and Moskotin, Maxim and Tretyakov, Ivan and Taniguchi, Takashi and Watanabe, Kenji and Goltsman, Gregory and Geim, Andre K and Fedorov, Georgy and  Svintsov, D. and Bandurin, D. A.},
  journal={Nature communications},
  volume={12},
  number={1},
  pages={543},
  year={2021},
  publisher={Nature Publishing Group UK London},
  url = {https://www.nature.com/articles/s41467-020-20721-z}
}

@article{Gorbenko2025,
  title = {Lateral Plasmonic Superlattice in Strongly Dissipative Regime},
  volume = {122},
  ISSN = {1090-6487},
  url = {http://dx.doi.org/10.1134/S0021364024604081},
  DOI = {10.1134/s0021364024604081},
  number = {1},
  journal = {JETP Letters},
  publisher = {Pleiades Publishing Ltd},
  author = {Gorbenko,  I. V. and Kachorovskii,  V. Yu.},
  year = {2025},
  month = jun,
  pages = {55–64}
}

@article{Muravev2023,
  title = {{Demonstration of the plasmonic THz phase shifter at room temperature}},
  volume = {123},
  pages = {052104},
  ISSN = {1077-3118},
  url = {http://dx.doi.org/10.1063/5.0160612},
  number = {5},
  journal = {Applied Physics Letters},
  publisher = {AIP Publishing},
  author = {Dzhikirba,  K. R. and Shuvaev,  A. and Khudaiberdiev,  D. and Kukushkin,  I. V. and Muravev,  V. M.},
  year = {2023},
  month = jul 
}

@article{Muravev2022,
  title = {{Tunable terahertz phase shifter based on GaAs semiconductor technology}},
  volume = {121},
  pages = {051101},
  ISSN = {1077-3118},
  url = {http://dx.doi.org/10.1063/5.0101737},
  DOI = {10.1063/5.0101737},
  number = {5},
  journal = {Applied Physics Letters},
  publisher = {AIP Publishing},
  author = {Muravev,  V. M. and Shuvaev,  A. and Astrakhantseva,  A. S. and Gusikhin,  P. A. and Kukushkin,  I. V. and Pimenov,  A.},
  year = {2022},
  month = aug 
}

@article{Moiseenko2020,
  title = {Amplified propagating plasmon in asymmetrical graphene periodic structure},
  volume = {4},
  ISSN = {2399-6528},
  url = {http://dx.doi.org/10.1088/2399-6528/aba634},
  DOI = {10.1088/2399-6528/aba634},
  number = {7},
  journal = {Journal of Physics Communications},
  publisher = {IOP Publishing},
  author = {Moiseenko,  I M and Popov,  V V and Fateev,  D V},
  year = {2020},
  month = jul,
  pages = {071001}
}

@article{Lusakowski2014,
  title = {Plasmon dispersions in high electron mobility terahertz detectors},
  volume = {104},
  pages = {263514},
  ISSN = {1077-3118},
  url = {http://dx.doi.org/10.1063/1.4886970},
  DOI = {10.1063/1.4886970},
  number = {26},
  journal = {Applied Physics Letters},
  publisher = {AIP Publishing},
  author = {Białek,  M. and Czapkiewicz,  M. and Wróbel,  J. and Umansky,  V. and Łusakowski,  J.},
  year = {2014},
  month = jun 
}

@article{Allen2002,
  title = {Terahertz photoconductivity and plasmon modes in double-quantum-well field-effect transistors},
  volume = {81},
  ISSN = {1077-3118},
  url = {http://dx.doi.org/10.1063/1.1497433},
  DOI = {10.1063/1.1497433},
  number = {9},
  journal = {Applied Physics Letters},
  publisher = {AIP Publishing},
  author = {Peralta,  X. G. and Allen,  S. J. and Wanke,  M. C. and Harff,  N. E. and Simmons,  J. A. and Lilly,  M. P. and Reno,  J. L. and Burke,  P. J. and Eisenstein,  J. P.},
  year = {2002},
  month = aug,
  pages = {1627–1629}
}

@article{Lee1983,
  title = {Low field mobility of 2-d electron gas in modulation doped {A}l$_{x}${G}a1$_{1-x}${A}s/{G}a{A}s layers},
  volume = {54},
  ISSN = {1089-7550},
  url = {http://dx.doi.org/10.1063/1.331922},
  DOI = {10.1063/1.331922},
  number = {11},
  journal = {Journal of Applied Physics},
  publisher = {AIP Publishing},
  author = {Lee,  K. and Shur,  M. S. and Drummond,  T. J. and Morko\c{c},  H.},
  year = {1983},
  month = Nov,
  pages = {6432–6438}
}

@article{Armakavicius2024,
  title = {Electron effective mass in GaN revisited: New insights from terahertz and mid-infrared optical Hall effect},
  volume = {12},
  pages = {021114},
  ISSN = {2166-532X},
  url = {http://dx.doi.org/10.1063/5.0176188},
  DOI = {10.1063/5.0176188},
  number = {2},
  journal = {APL Materials},
  publisher = {AIP Publishing},
  author = {Armakavicius,  Nerijus and Knight,  Sean and K\"{u}hne,  Philipp and Stanishev,  Vallery and Tran,  Dat Q. and Richter,  Steffen and Papamichail,  Alexis and Stokey,  Megan and Sorensen,  Preston and Kilic,  Ufuk and Schubert,  Mathias and Paskov,  Plamen P. and Darakchieva,  Vanya},
  year = {2024},
  month = Feb 
}

@article{Pashnev2020,
  title = {Experimental evidence of temperature dependent effective mass in {AlGaN/GaN} heterostructures observed via THz spectroscopy of 2D plasmons},
  volume = {117},
  pages = {162101},
  ISSN = {1077-3118},
  url = {http://dx.doi.org/10.1063/5.0022600},
  number = {16},
  journal = {Applied Physics Letters},
  publisher = {AIP Publishing},
  author = {Pashnev,  Daniil and Korotyeyev,  Vadym V. and Jorudas,  Justinas and Kaplas,  Tommi and Janonis,  Vytautas and Urbanowicz,  Andrzej and Kašalynas,  Irmantas},
  year = {2020},
  month = Oct 
}

@article{Hofmann2012,
  title = {Temperature dependent effective mass in AlGaN/GaN high electron mobility transistor structures},
  volume = {101},
  pages = {192102},
  ISSN = {1077-3118},
  url = {http://dx.doi.org/10.1063/1.4765351},
  number = {19},
  journal = {Applied Physics Letters},
  publisher = {AIP Publishing},
  author = {Hofmann,  T. and K\"{u}hne,  P. and Sch\"{o}che,  S. and Chen,  Jr-Tai and Forsberg,  U. and Janzén,  E. and Ben Sedrine,  N. and Herzinger,  C. M. and Woollam,  J. A. and Schubert,  M. and Darakchieva,  V.},
  year = {2012},
  month = Nov 
}

@article{Dzhikirba2023,
  title = {Demonstration of the plasmonic THz phase shifter at room temperature},
  volume = {123},
  ISSN = {1077-3118},
  url = {http://dx.doi.org/10.1063/5.0160612},
  number = {5},
  journal = {Applied Physics Letters},
  publisher = {AIP Publishing},
  author = {Dzhikirba,  K. R. and Shuvaev,  A. and Khudaiberdiev,  D. and Kukushkin,  I. V. and Muravev,  V. M.},
  year = {2023},
  month = July 
}

@misc{Ioffe,
  howpublished = {\url{https://www.ioffe.ru/SVA/NSM/Semicond/AlGaAs/basic.html}}
}

@article{Dub2026,
  title = {Effect of temperature on 2D terahertz plasmons in AlGaN/GaN heterostructures},
  volume = {16},
  pages = {12163},
  ISSN = {2045-2322},
  url = {https://www.nature.com/articles/s41598-026-41524-0},
  number = {1},
  journal = {Scientific Reports},
  publisher = {Springer Science and Business Media LLC},
  author = {Dub,  M. and Sai,  P. and Yavorskiy,  D. and Ivonyak,  Y. and Seweryn,  A. and Godlewski,  M. and Prystawko,  P. and Kucharski,  R. and Cywiński,  G. and Knap,  W. and Rumyantsev,  S.},
  year = {2026},
  month = Mar 
}

@article{Stern1967,
  title = {Polarizability of a Two-Dimensional Electron Gas},
  volume = {18},
  ISSN = {0031-9007},
  url = {http://dx.doi.org/10.1103/PhysRevLett.18.546},
  DOI = {10.1103/physrevlett.18.546},
  number = {14},
  journal = {Physical Review Letters},
  publisher = {American Physical Society (APS)},
  author = {Stern,  Frank},
  year = {1967},
  month = apr,
  pages = {546–548}
}

@ARTICLE{Chaplik1972,
   title        = "Possible Crystallization of Charge Carriers in Low-Density Inversion Layers",
   author       = "A. V. Chaplik",
   year         = "1972",
   journal      = "Sov. Phys. JETP",
   volume       = "35",
   pages        = "395",
   url = {http://www.jetp.ras.ru/cgi-bin/dn/e_035_02_0395.pdf},
}

@article{Gorbenko2026b,
  title = {Tunable massive and acoustic plasmons in two-dimensional plasmonic crystals},
  volume = {1},
  pages = {000052},
  ISSN = {3070-2240},
  url = {http://dx.doi.org/10.1103/kkth-j4wx},
  DOI = {10.1103/kkth-j4wx},
  journal = {APS Open Science},
  publisher = {American Physical Society (APS)},
  author = {Gorbenko,  I. V. and Gusikhin,  P. A. and Kachorovskii,  V. Yu. and Muravev,  V. M.},
  year = {2026},
  month = June 
}

@Article{Dub2024,
AUTHOR = {Dub, Maksym and Sai, Pavlo and Prystawko, Pawel and Knap, Wojciech and Rumyantsev, Sergey},
TITLE = "{Absorption Spectra of AlGaN/GaN Terahertz Plasmonic Crystals—Experimental Validation of Analytical Approach}",
JOURNAL = {Nanomaterials},
VOLUME = {14},
YEAR = {2024},
NUMBER = {18},
pages = {1502},
URL = {https://www.mdpi.com/2079-4991/14/18/1502},
PubMedID = {39330659},
ISSN = {2079-4991},
DOI = {10.3390/nano14181502}
}

@article{Khisameeva2025,
  title = {{Spectrum of plasma excitations in a plasmonic crystal fabricated in an AlGaAs/GaAs heterostructure}},
  volume = {7},
  ISSN = {2643-1564},
  url = {http://dx.doi.org/10.1103/3gnt-w1zj},
  number = {3},
  pages = {033224},
  journal = {Physical Review Research},
  publisher = {American Physical Society (APS)},
  author = {Khisameeva,  A. R. and Shuvaev,  A. and Zabolotnykh,  A. A. and Astrakhantseva,  A. S. and Khudaiberdiev,  D. A. and Pimenov,  A. and Kukushkin,  I. V. and Muravev,  V. M.},
  year = {2025},
  month = sep 
}

@article{Olbrich2011,
  title = {Classical ratchet effects in heterostructures with a lateral periodic potential},
  volume = {83},
  pages = {165320},
  ISSN = {1550-235X},
  url = {http://dx.doi.org/10.1103/PhysRevB.83.165320},
  number = {16},
  journal = {Physical Review B},
  publisher = {American Physical Society (APS)},
  author = {Olbrich,  P. and Karch,  J. and Ivchenko,  E. L. and Kamann,  J. and M\"{a}rz,  B. and Fehrenbacher,  M. and Weiss,  D. and Ganichev,  S. D.},
  year = {2011},
  month = apr 
}

@article{Gorbenko2024,
  title = {Lateral plasmonic crystals: Tunability, dark modes, and weak-to-strong coupling transition},
  author = {Gorbenko, Ilya and Kachorovskii, Valentin},
  journal = {Phys. Rev. B},
  volume = {110},
  issue = {15},
  pages = {155406},
  numpages = {20},
  year = {2024},
  month = {Oct},
  publisher = {American Physical Society},
  doi = {10.1103/PhysRevB.110.155406},
  url = {https://link.aps.org/doi/10.1103/PhysRevB.110.155406}
}

@article{Sai2023,
  title = {Electrical Tuning of Terahertz Plasmonic Crystal Phases},
  author = {Sai, P. and Korotyeyev, V. V. and Dub, M. and S\l{}owikowski, M. and Filipiak, M. and But, D. B. and Ivonyak, Yu. and Sakowicz, M. and Lyaschuk, Yu. M. and Kukhtaruk, S. M. and Cywi\ifmmode \acute{n}\else \'{n}\fi{}ski, G. and Knap, W.},
  journal = {Phys. Rev. X},
  volume = {13},
  issue = {4},
  pages = {041003},
  numpages = {18},
  year = {2023},
  month = {Oct},
  publisher = {American Physical Society},
  doi = {10.1103/PhysRevX.13.041003},
  url = {https://link.aps.org/doi/10.1103/PhysRevX.13.041003}
}

@article{Popov2011,
  url = {https://doi.org/10.1063/1.3670321},
  year = {2011},
  month = dec,
  publisher = {{AIP} Publishing},
  volume = {99},
  pages = {243504},
  number = {24},
  author = {V. V. Popov and D. V. Fateev and T. Otsuji and Y. M. Meziani and D. Coquillat and W. Knap},
  title = {Plasmonic terahertz detection by a double-grating-gate field-effect transistor structure with an asymmetric unit cell},
  journal = {Applied Physics Letters}
}

@article{Monch2023,
  doi = {10.1103/physrevb.107.115408},
  url = {https://doi.org/10.1103/physrevb.107.115408},
  year = {2023},
  month = mar,
  publisher = {American Physical Society ({APS})},
  volume = {107},
  pages = {115408},
  number = {11},
  author = {E. M\"{o}nch and S. O. Potashin and K. Lindner and I. Yahniuk and L. E. Golub and V. Yu. Kachorovskii and V. V. Bel{\textquotesingle}kov and R. Huber and K. Watanabe and T. Taniguchi and J. Eroms and D. Weiss and S. D. Ganichev},
  title = {Cyclotron and magnetoplasmon resonances in bilayer graphene ratchets},
  journal = {Physical Review B}
}

@article{Monch2022,
  doi = {10.1103/physrevb.105.045404},
  url = {https://doi.org/10.1103/physrevb.105.045404},
  year = {2022},
  month = jan,
  publisher = {American Physical Society ({APS})},
  volume = {105},
  number = {4},
  pages = {045404},
  author = {E. M\"{o}nch and S. O. Potashin and K. Lindner and I. Yahniuk and L. E. Golub and V. Yu. Kachorovskii and V. V. Bel{\textquotesingle}kov and R. Huber and K. Watanabe and T. Taniguchi and J. Eroms and D. Weiss and S. D. Ganichev},
  title = {Ratchet effect in spatially modulated bilayer graphene: Signature of hydrodynamic transport},
  journal = {Physical Review B}
}

@article{Sai2021,
  url = {https://doi.org/10.1103/physrevb.104.045301},
  year = {2021},
  month = jul,
  publisher = {American Physical Society ({APS})},
  volume = {104},
  pages = {045301},
  number = {4},
  author = {P. Sai and S. O. Potashin and M. Szo{\l}a and D. Yavorskiy and G. Cywi{\'{n}}ski and P. Prystawko and J. {\L}usakowski and S. D. Ganichev and S. Rumyantsev and W. Knap and V. Yu. Kachorovskii},
  title = {Beatings of ratchet current magneto-oscillations in {GaN}-based grating gate structures: Manifestation of spin-orbit band splitting},
  journal = {Physical Review B}
}

@article{Hubmann2020,
  url = {https://doi.org/10.1103/physrevresearch.2.033186},
  year = {2020},
  month = aug,
  publisher = {American Physical Society ({APS})},
  volume = {2},
  pages = {033186},
  number = {3},
  author = {S. Hubmann and V. V. Bel{\textquotesingle}kov and L. E. Golub and V. Yu. Kachorovskii and M. Drienovsky and J. Eroms and D. Weiss and S. D. Ganichev},
  title = {Giant ratchet magneto-photocurrent in graphene lateral superlattices},
  journal = {Physical Review Research}
}

@article{Faltermeier2018,
  url = {https://doi.org/10.1016/j.physe.2018.04.001},
  year = {2018},
  month = jul,
  publisher = {Elsevier {BV}},
  volume = {101},
  pages = {178--187},
  author = {P. Faltermeier and G.V. Budkin and S. Hubmann and V.V. Bel{\textquotesingle}kov and L.E. Golub and E.L. Ivchenko and Z. Adamus and G. Karczewski and T. Wojtowicz and D.A. Kozlov and D. Weiss and S.D. Ganichev},
  title = {{Circular and linear magnetic quantum ratchet effects in dual-grating-gate CdTe-based nanostructures}},
  journal = {Physica E: Low-dimensional Systems and Nanostructures}
}

@article{Faltermeier2017,
  title = {{Magnetic quantum ratchet effect in (Cd,Mn)Te- and CdTe-based quantum well structures with a lateral asymmetric superlattice}},
  author = {Faltermeier, P. and Budkin, G. V. and Unverzagt, J. and Hubmann, S. and Pfaller, A. and Bel'kov, V. V. and Golub, L. E. and Ivchenko, E. L. and Adamus, Z. and Karczewski, G. and Wojtowicz, T. and Popov, V. V. and Fateev, D. V. and Kozlov, D. A. and Weiss, D. and Ganichev, S. D.},
  journal = {Phys. Rev. B},
  volume = {95},
  issue = {15},
  pages = {155442},
  numpages = {12},
  year = {2017},
  month = {Apr},
  publisher = {American Physical Society},
  url = {https://link.aps.org/doi/10.1103/PhysRevB.95.155442}
}

@article{Muravjov2010,
    author = {Muravjov, A. V. and Veksler, D. B. and Popov, V. V. and Polischuk, O. V. and Pala, N. and Hu, X. and Gaska, R. and Saxena, H. and Peale, R. E. and Shur, M. S.},
    title = "{Temperature dependence of plasmonic terahertz absorption in grating-gate gallium-nitride transistor structures}",
    journal = {Applied Physics Letters},
    volume = {96},
    number = {4},
    pages = {042105},
    year = {2010},
    month = {01},
    issn = {0003-6951},
    doi = {10.1063/1.3292019},
    url = {https://doi.org/10.1063/1.3292019}
}

@article{Ivchenko2011, title={Ratchet effects in quantum wells with a lateral superlattice}, volume={93}, DOI={10.1134/s002136401111004x}, number={11}, journal={JETP Letters}, author={Ivchenko, E. L. and Ganichev, S. D.}, year={2011}, pages={673–682}}

@article{Mikhailov1998,
  title = {Plasma instability and amplification of electromagnetic waves in low-dimensional electron systems},
  author = {Mikhailov, S. A.},
  journal = {Phys. Rev. B},
  volume = {58},
  issue = {3},
  pages = {1517--1532},
  numpages = {0},
  year = {1998},
  month = {Jul},
  publisher = {American Physical Society},
  doi = {10.1103/PhysRevB.58.1517},
  url = {https://link.aps.org/doi/10.1103/PhysRevB.58.1517}
}

@article{Rozhansky2015,
  title = {Helicity-Driven Ratchet Effect Enhanced by Plasmons},
  author = {Rozhansky, I. V. and Kachorovskii, V. Yu. and Shur, M. S.},
  journal = {Phys. Rev. Lett.},
  volume = {114},
  issue = {24},
  pages = {246601},
  numpages = {5},
  year = {2015},
  month = {Jun},
  publisher = {American Physical Society},
  doi = {10.1103/PhysRevLett.114.246601}
}

@article{Olbrich2016,
  title = {Terahertz ratchet effects in graphene with a lateral superlattice},
  author = {Olbrich, P. and Kamann, J. and K\"onig, M. and Munzert, J. and Tutsch, L. and Eroms, J. and Weiss, D. and Liu, Ming-Hao and Golub, L. E. and Ivchenko, E. L. and Popov, V. V. and Fateev, D. V. and Mashinsky, K. V. and Fromm, F. and Seyller, Th. and Ganichev, S. D.},
  journal = {Phys. Rev. B},
  volume = {93},
  issue = {7},
  pages = {075422},
  numpages = {15},
  year = {2016},
  month = {Feb},
  publisher = {American Physical Society},
  doi = {10.1103/PhysRevB.93.075422},
  url = {https://link.aps.org/doi/10.1103/PhysRevB.93.075422}
}

@article{Boubanga-Tombet2020,
  title = {Room-Temperature Amplification of Terahertz Radiation by Grating-Gate Graphene Structures},
  author = {Boubanga-Tombet, Stephane and Knap, Wojciech and Yadav, Deepika and Satou, Akira and But, Dmytro B. and Popov, Vyacheslav V. and Gorbenko, Ilya V. and Kachorovskii, Valentin and Otsuji, Taiichi},
  journal = {Phys. Rev. X},
  volume = {10},
  issue = {3},
  pages = {031004},
  numpages = {19},
  year = {2020},
  month = {Jul},
  publisher = {American Physical Society},
  url = {https://link.aps.org/doi/10.1103/PhysRevX.10.031004}
}

@article{Petrov2017,
  title = {Amplified-reflection plasmon instabilities in grating-gate plasmonic crystals},
  author = {Petrov, Aleksandr S. and Svintsov, Dmitry and Ryzhii, Victor and Shur, Michael S.},
  journal = {Phys. Rev. B},
  volume = {95},
  issue = {4},
  pages = {045405},
  numpages = {9},
  year = {2017},
  month = {Jan},
  publisher = {American Physical Society},
  doi = {10.1103/PhysRevB.95.045405},
  url = {https://link.aps.org/doi/10.1103/PhysRevB.95.045405}
}

@ARTICLE{Dyakonov1996,
  author={Dyakonov, M. and Shur, M.},
  journal={IEEE Transactions on Electron Devices}, 
  title={Detection, mixing, and frequency multiplication of terahertz radiation by two-dimensional electronic fluid}, 
  year={1996},
  volume={43},
  number={3},
  pages={380-387},
  doi={10.1109/16.485650}}

@article{Dyakonov1993,
  title = {Shallow water analogy for a ballistic field effect transistor: New mechanism of plasma wave generation by dc current},
  author = {Dyakonov, Michael and Shur, Michael},
  journal = {Phys. Rev. Lett.},
  volume = {71},
  issue = {15},
  pages = {2465--2468},
  numpages = {0},
  year = {1993},
  month = {Oct},
  publisher = {American Physical Society},
  doi = {10.1103/PhysRevLett.71.2465},
  url = {https://link.aps.org/doi/10.1103/PhysRevLett.71.2465}
}

@article{Kachorovskii2012,
author = {Kachorovskii,V. Yu.  and Shur,M. S. },
title = {Current-induced terahertz oscillations in plasmonic crystal},
journal = {Applied Physics Letters},
volume = {100},
number = {23},
pages = {232108},
year = {2012},
URL = { 
        https://doi.org/10.1063/1.4726273

    
}

}

@book{Maier2007,
title = "Plasmonics - Fundamentals and Applications",
author = "Maier, {Stefan Alexander}",
year = "2007",
isbn = "9781441941138",
publisher = "Springer",
url = "https://doi.org/10.1007/0-387-37825-1"
}

\end{document}